\documentclass[a4paper,11pt]{article}
\usepackage[dvipsnames]{xcolor}
\usepackage[utf8]{inputenc}
\usepackage[bbgreekl]{mathbbol}
\usepackage{geometry}
\usepackage{multicol}
\usepackage{float} 

\usepackage{extarrows}
\usepackage{xcolor}
\usepackage{amsmath, array, amssymb, amsfonts,amsthm}
\usepackage{mathrsfs}
\usepackage{upgreek}
\usepackage{xfrac}
\usepackage[inline]{enumitem}
\setlist{nolistsep}
\usepackage[italian, english]{babel}
\usepackage[all]{xy}
\usepackage{txfonts}  
\usepackage{sectsty}
\usepackage{booktabs}
\usepackage{caption}
\usepackage{dsfont}
\usepackage{mathtools}
\usepackage{slashed}
\usepackage[makeroom]{cancel}
\usepackage[hidelinks]{hyperref}
\usepackage{textcomp}
\usepackage{multicol}
\usepackage[title]{appendix}
\usepackage[square,numbers,sort,compress,comma,merge]{natbib}
\let\cite\citep 
\usepackage{hyperref}
\hypersetup{colorlinks=true, urlcolor=blue, citecolor=blue, linktoc=page}

\usepackage{tikz}
\usepackage{tikz-cd}
\usetikzlibrary{cd}
\tikzcdset{
arrow style=tikz,
diagrams={>={Straight Barb[scale=0.8]}}
}
\usetikzlibrary{matrix,arrows,decorations.pathmorphing}

\DeclareMathAlphabet{\mathpzc}{OT1}{pzc}{m}{it}

\usepackage{fancybox}

\usepackage{mathrsfs}
\usepackage{scrextend}

\definecolor{PineGreen}{cmyk}{0.92, 0, 0.59, 0.25}
\definecolor{blue-violet}{rgb}{0.54, 0.17, 0.89}

\allowdisplaybreaks

\usepackage{slashed}
\usepackage{amsmath, dsfont, xfrac}

\usepackage[normalem]{ulem}

\usepackage{graphicx}
\usepackage{dcolumn}
\usepackage{bm}
\usepackage{hyperref}
\usepackage[mathlines]{lineno}
\usepackage{xcolor}
\usepackage[makeroom]{cancel}
\usepackage{upgreek}

\newcommand{\M}{\mathcal{M}}

\newcommand{\RR}{\mathbb{R}}

\newcommand{\T}{\mathcal{T}}
\newcommand{\G}{\mathcal{G}}
\renewcommand{\H}{\mathcal{H}}

\newcommand{\U}{\mathcal{U}}

\renewcommand{\O}{\mathcal{O}}

\newcommand{\vphi}{\varphi}

\newcommand{\rarrow}{\rightarrow}

\newcommand{\s}{\sigma}

\renewcommand{\-}{^{-1}}

\usepackage{color}
\usepackage{graphicx}
\usepackage{mathtools, slashed}

\definecolor{dgr}{RGB}{0,100,0}

\definecolor{PineGreen}{cmyk}{0.92, 0, 0.59, 0.25}

\DeclareMathOperator{\Diff}{Diff}

\def\be{\begin{equation}}
\def\ee{\end{equation}}
\def\bea{\begin{eqnarray}}
\def\eea{\end{eqnarray}}

\def\g{\gamma}

\def\ie{\textit{i.e. }}
\def\eg{\textit{e.g. }}

\def\spartial
{\slashed{\partial}}

\def\vspin{\psi}

\begin{document}

\title{\vspace{-1.2cm}Invariant dynamical degrees of freedom in the \\ Rarita-Schwinger model via the Dressing Field Method}

\author{J. T. \textsc{François} $\,{}^{a,\, b,\, c,\,
*}$ \and L. \textsc{Ravera} $\,{}^{d,\,e,\,f,\,\star}$ }

\date{}

\maketitle
\begin{center}
\vskip -0.8cm
\noindent
${}^a$ Department of Philosophy, University of Graz -- Uni Graz. \\
Heinrichstraße 26/5, 8010 Graz, Austria.\\[1mm]
 
${}^b$ Department of Mathematics \& Statistics, Masaryk University -- MUNI.\\
Kotlářská 267/2, Veveří, Brno, Czech Republic.\\[1mm] 

${}^c$ Department of Physics, Mons University -- UMONS.\\
20 Place du Parc, 7000 Mons, Belgium.\\[1mm]

${}^d$ DISAT, Politecnico di Torino -- PoliTo. \\
Corso Duca degli Abruzzi 24, 10129 Torino, Italy. \\[1mm]

${}^e$ Istituto Nazionale di Fisica Nucleare, Section of Torino -- INFN. \\
Via P. Giuria 1, 10125 Torino, Italy. \\[1mm]

${}^f$ \emph{Grupo de Investigación en Física Teórica} -- GIFT, UCSC. \\
Universidad Cat\'{o}lica De La Sant\'{i}sima Concepci\'{o}n (UCSC), \\ Alonso de Ribera 2850, Concepción, Chile. \\[1mm]

\vspace{1mm}

${}^*$ {\small{jordan.francois@uni-graz.at}} \qquad \quad ${}^\star$ {\small{lucrezia.ravera@polito.it}}
\end{center}

\begin{abstract}
We revisit the invariant propagating degrees of freedom for the Rarita-Schwinger (RS) model using the Dressing Field Method (DFM), focusing on the four-dimensional theory.
The DFM is a systematic tool to achieve gauge invariance by extracting the physical degrees of freedom representing relations among field variables.
Our analysis supports the fact that the massless RS system propagates both a spin-$3/2$ and a spin-$1/2$ fields.  

\end{abstract}

\vspace{2mm}

\noindent
\textbf{Keywords}: Rarita-Schwinger, Gauge invariance, Physical degrees of freedom, Dressing Field Method.

\tableofcontents

\clearpage
\section{Introduction}
\label{Introduction}

Originally formulated by Fierz and Pauli \cite{Fierz:1939ix} and subsequently recast in a simpler form by Rarita and Schwinger \cite{Rarita:1941mf}, the theory of vector-spinor fields plays a fundamental role in supersymmetric field theories.
In particular, in supergravity its massless version governs the dynamics of the gravitino, the supersymmetric partner of the graviton \cite{Freedman:1976xh,Deser:1976eh,VanNieuwenhuizen:1981ae,Freedman:2012zz,RauschdeTraubenberg:2020kol}. 
At the free level, the Rarita-Schwinger (RS) Lagrangian features a local fermionic gauge symmetry and by the absence of an independent dynamics for the temporal component of the vector-spinor $\psi_\mu$. This is at the heart of the problem of determining the actual number of physical, dynamical degrees of freedom (d.o.f.) of the theory.

According to the standard account, the massless RS field in four spacetime dimensions propagates only helicity-$\pm 3/2$ states. 
The arguments underlying this identification involve the interplay between the field equations, the gamma-tracelessness and covariant divergencelessness conditions, $\gamma^\mu\psi_\mu=0$ and $\partial^\mu\psi_\mu=0$, 
as well as the freedom to perform residual gauge transformations \cite{Fradkin:1977wv,Senjanovic:1977vr,Pilati:1977ht,VanNieuwenhuizen:1981ae}. 
Yet, the interpretation of the resulting field content requires special care, the presence of a propagating, physical helicity-$\pm 1/2$ remains a question worth investigating \cite{Valenzuela:2022gbk,Valenzuela:2023aoa,Andrianopolietal}. 

Rather than addressing this problem through the implementation of gauge fixings, we propose to examine it by reformulating the RS model in terms of manifestly \emph{relational} variables -- understood as gauge-invariant, background-independent quantities that mutually define one another and whose dynamics is inherently intertwined.
The framework adopted for this purpose is the Dressing Field Method (DFM) \cite{Francois2023-a,JTF-Ravera2024gRGFT,JTF-Ravera2024ususyDFM,JTF-Ravera2024NRrelQM,JTF-RaveraNoBdyPb2025,Francois:2026qjv},
already employed in supersymmetric contexts \cite{JTF-Ravera2024-SUSY,JTF-Ravera2025DFMSusyReview&Misu}. 
In those earlier investigations, however, the focus was on the construction of dressed, relational field variables rather than on the explicit characterization of their physical d.o.f.
Here, we revisit the dressed formulation of the massless RS theory with precisely this aim, paying particular attention to the emergence of a gauge-invariant, propagating spin-$1/2$ field within the relational field content of the theory.
The relevance of the DFM to the problem at hand stems from the fact that, once a dressing field is built, it allows us to construct composite (``self-dressed") fields which are automatically invariant under the spinorial gauge symmetry, rather than selecting particular configurations within their gauge orbits. 
This allows us to investigate the dynamical status of the different components of the RS field in a manifestly gauge-invariant setting.
Within this framework, we find that the dressed vector-spinor supports both a propagating spin-$3/2$ component and a propagating spin-$1/2$ field. 
By further exploiting the Behrends-Fronsdal (also known as Ogievetsky-Sokatchev) decomposition \cite{Behrends:1957rup,VanNieuwenhuizen:1981ae,Ogievetsky:1976qs} -- and other decompositions that we relate to one another -- we make the latter sector explicit in the form of a gauge-invariant spin-$1/2$ field whose dynamics is governed by the massless Dirac equation, in addition to a gauge-invariant field with spin-$3/2$ sector. 
The very possibility of identifying such a dynamical spinorial sector within the dressed formulation lends support to an interpretation of the physical content of the massless RS theory beyond the conventional two-helicity picture.
The present investigation complements \cite{Andrianopolietal}, where the same conclusion is reached through Hamiltonian and Lagrangian analyses and an explicit helicity analysis based on the Pauli-Lubanski operator. 
The two works provide complementary accounts of the same puzzle, the distinctive contribution of the present one being to elucidate the physical status of the helicity-$\pm 1/2$ modes from a manifestly relational, gauge-invariant standpoint.

The paper is organized as follows: 
In Section \ref{A manifestly gauge-invariant formulation: the Dressing Field Method}, we recall the basics of the DFM.
Moreover, to illustrate the workings of the DFM and familiarize the reader with this formalism, we first revisit the paradigmatic example of Maxwell's electromagnetism (EM) before proceeding to the analysis of the RS model.
In Section \ref{RS model}, we briefly review the massless RS model, its field equations, the underlying gauge symmetry, and useful decompositions of the vector-spinor $\psi_\mu$. 
In Section \ref{Dressing Field Method for the Rarita-Schwinger model}, we provide the manifestly gauge-invariant DFM description of the RS model, discussing the result by adopting and comparing different decomposition of the vector-spinor. 
Section \ref{Conclusions} summarizes our results and discusses future developments.

\section{A manifestly invariant formulation: the Dressing Field Method}
\label{A manifestly gauge-invariant formulation: the Dressing Field Method}

We review the basics of the DFM. 
This framework allows the construction of manifestly gauge-invariant field variables directly from the original gauge-dependent ones, without resorting to gauge fixing. The resulting \emph{dressed fields} are \emph{relational} objects that encode the gauge-invariant physical content of the theory in a strict (not merely quasi-)invariant manner under the original gauge symmetry. The \emph{dressed Lagrangian} is always \emph{strictly invariant} by construction, and the corresponding field equations, while having the same \emph{functional} form of the bare ones,
are expressed solely in terms of the physical, gauge-invariant d.o.f. The DFM makes the gauge-invariant structure fully explicit from the outset in any field theory.

\subsection{DFM for gauge symmetries}
\label{Dressing Field Method for gauge symmetries}

Via the DFM \cite{Francois2023-a,JTF-Ravera2024gRGFT,JTF-Ravera2024-SUSY,JTF-Ravera2024ususyDFM,JTF-Ravera2024NRrelQM,JTF-Ravera2025DFMSusyReview&Misu,JTF-RaveraNoBdyPb2025} one produces gauge-invariant variables out of the field space $\Phi=\{\upphi\}$ of a general-relativistic Gauge Field Theory (gRGFT). We remind the dressing procedure can be implemented, via the DFM, both in the case of internal gauge symmetries $\mathcal{H}$ and in the case of $\Diff(M)$ ($M$ being the spacetime manifold). Here, given the focus of this work, we briefly review the application of the DFM to gauge symmetries, recalling first the kinematics and then the dynamics.

\paragraph{Kinematics}

Consider a Gauge Field Theory (GFT) with field content $\upphi=\lbrace{ A, \varphi \rbrace}$, where $A$ is the 1-form gauge potential and $\varphi$ represents the matter fields content, both supporting the action of the gauge group $\mathcal{H}$ -- \eg Yang-Mills theory and QED -- so that they gauge-transform as
\begin{align} \label{gaugetrAvphi}
    A^{\gamma}:= \gamma\- A \gamma + \gamma\- d\gamma\,, \quad \varphi^{\gamma}:= \gamma\- \varphi\,, \quad \gamma \in \H \,.
\end{align}
A \emph{dressing field} is a group-valued field, a smooth map,
\begin{align} \label{dressing-field-101}
    u : M \rightarrow H \,, \quad \text{ s.t. }\quad u^{\gamma} = \gamma\- u \,, \quad \gamma \in \H \,.
\end{align}
A key aspects of the DFM it that a dressing field should always be extracted from the field content of the theory. This means that it has to be a \emph{field-dependent dressing field} $u=u[\upphi]$, so that $u^{\gamma} := u[\upphi^{\gamma}] = \gamma
\- u [\upphi]$.

When such a dressing field is found or built, we can define the \emph{dressed fields} $\upphi^{u} = \lbrace{ A^u , \varphi^u \rbrace}$,  given by
\begin{align} \label{dressed-fields}
    A^{u}:= u\- A u + u\- du\,, \quad \varphi^{u}:= u\- \varphi \,.
\end{align}
This illustrates the DFM ``rule of thumb": To dress fields or functionals thereof, we compute first their gauge transformations, then formally substitute the gauge parameter $\gamma$ with the dressing field $u$. The resulting expressions are $\H$-invariant by construction.
We stress, however, that since $u \notin \H$, dressed fields are not gauge transformed fields, and in particular a dressing via the DFM \emph{is not} a gauge fixing, as explained in detail in \eg \cite{Berghofer-Francois2024,JTF-Ravera2025DFMSusyReview&Misu}.

When $u=u[\upphi]$ is a field-dependent dressing field, the DFM has a natural
\emph{relational} interpretation \cite{JTF-Ravera2024c,JTF-Ravera2024gRGFT}:
the dressed fields $\{A^{u[A, \vphi]}, \vphi^{u[A, \vphi]}\}$ in \eqref{dressed-fields} represent the \emph{gauge-invariant} \emph{relations} among the physical internal d.o.f. \mbox{embedded} in $\{A, \vphi\}$ -- see \eg \cite{Ravera-JTF-Berghofer2025} for an expanded discussion.

\paragraph{Dynamics}

The dynamics of a GFT is specified by a Lagrangian $L=L(\upphi)$, that is typically required to be quasi-invariant under $\H$, \ie $L(\upphi^{\gamma})=L(\upphi) + dB(\gamma;\upphi)$, for $\gamma \in \H$. This guarantees the $\H$-covariance of the field equations $E(\upphi)=0$ extracted from $L$.

Given a dressing $u$, we define the \emph{dressed \mbox{Lagrangian}}
\begin{align} \label{dressed-Lagrangian-int}
    L(\upphi^{u}):=L(\upphi) + dB(u;\upphi)\,,
\end{align}
which is strictly $\H$-invariant by construction
{(indeed, it is a functional of the dressed, $\H$-invariant fields $\upphi^{u}$; the right-hand side of \eqref{dressed-Lagrangian-int} shows the ``unfolding" of the dressing in terms of bare variables)} -- this is a case of the DFM rule of thumb. The field equations for the dressed fields, $E(\upphi^{u})=0$, have the \emph{same functional expression} as those of the ``bare" fields: here they still differ by a boundary term, see \cite{JTF-Ravera2024gRGFT}. The dressed field equations are \emph{deterministic}, they specify uniquely the evolution of the physical {internal} d.o.f. represented by the dressed fields \eqref{dressed-fields}.

\paragraph{Transformations of the 2nd kind}

Since this will be relevant in the current investigation, let us mention here that dressed objects may exhibit, in particular, so-called \emph{transformations of the 2nd kind},\footnote{Let us also recall, for the sake of completeness, that, if the symmetry reduced via the DFM is only a subgroup of the full symmetry group of the theory, the dressed fields exhibit residual tranformations, under the residual (gauge) symmetry group, which are called \emph{residual transformations of the 1st kind}. The latter, however, will not be a focus of the present investigation, as here the gauge group will be fully reduced.} resulting from a possible ``ambiguity" in the choice of dressing field: Two dressing fields $u$, $u'$ may a priori be related by $u'=u g$, where $g^\gamma =g$. 
Such maps form a group under pointwise multiplication, $\G :=\left\{ g: M \rightarrow H\, |\, g^\gamma =g \right\}$, called  the 
\emph{group of transformations of the 2nd kind}. We may write its action on a dressing field by $u^{g}=u g$. Transformations of the 2nd kind have been shown to encode \emph{physical reference frame covariance} \cite{JTF-Ravera2024NRrelQM,Francois:2025lqn,Francois:2026qjv}. We remark that tranformations of the 2nd kind, even if they are typically local,
\emph{are not} residual gauge transformations -- the dressed theory is invariant
by construction under the gauge symmetry that is reduced via the DFM.

\paragraph{Differences between the DFM and gauge fixing}

Let us conclude this brief review by highlighting some differences between the DFM and gauge fixing, following \eg \cite{JTF-Ravera2024gRGFT,JTF-Ravera2024-SUSY,JTF-Ravera2025DFMSusyReview&Misu,Berghofer-Francois2024}. It is evident, by the very definition of a dressing field, that is from the way it gauge-transforms, that $u \notin \H$. This is a crucial fact of the DFM: Despite the formal analogy with gauge-transformed fields, the dressed fields are not gauge transformations. The dressed fields $\{A^{u}, \vphi^{u}\}$ in \eqref{dressed-fields} \emph{are not} a point in the gauge $\H$-orbit $\O^{\H}_{\{A, \vphi\}}$ of $\{A, \vphi\}$. Hence, $\{A^{u}, \vphi^{u}\}$
\emph{must not} be confused with a gauge fixing of the bare variables $\{A, \vphi
\}$, namely with a point on a gauge-fixing slice. Contrary to a gauge fixing,
the ``dressing operation" is not a map from $\Phi$ to itself, but from $\Phi$ to the space of dressed fields $\Phi^{u}$, only isomorphic to a sub-bundle of $\Phi$. In particular, if one considers a complete symmetry reduction via an $\H$-dressing field, then $\Phi^{u}$ is readily understood as a \emph{coordinatization of the moduli space} $\M$ -- or of a region $\U \subset \M$. Furthermore, dressed fields are \emph{relational variables}, while representatives fields located on a gauge-fixing slice are not.
Other well-known approaches to achieve or, at least, characterize gauge-invariance are \eg the constrained Hamiltonian formalism \cite{Bergmann1961,Dirac1964,Hanson1976,Henneaux:1990au,Henneaux-Teitelboim,Anderson:1951ta,Castellani:1981us,Pons:2004pp,Cawley}, symplectic reduction (in various forms), BRST cohomology \cite{Becchi:1996yh,Stora1984}, the Fröhlich-Morchio-Strocchi (FMS) \cite{Frohlich-Morchio-Strocchi81, Maas2019, Maas-et-al2021, Maas2023} mechanism,\footnote{Let us also mention here that both the DFM and FMS approaches bypass the notion of spontaneous symmetry breaking \cite{Francois2018, Berghofer-et-al2023}.} etc.
The DFM, however, differs conceptually and technically from the former approaches (see \eg \cite{JTF-Ravera2024gRGFT,Francois:2026qjv}), while bearing a closer affinity to the FMS mechanism insofar as both rely on the explicit construction of manifestly gauge-invariant composite field variables.

Before delving into the analysis of the RS model and thus applying the DFM to a vector-spinor field, we revisit its application to a simpler and more familiar setting, namely Maxwell's electrodynamics, to acquaint the reader with the formalism.

\subsection{Maxwell model with the DFM as a simple example}
\label{Maxwell model as a simple example}

Here we consider the simple case of EM, with gauge group $\U(1):= \left\{ \gamma, \eta: M \rarrow U(1)\, |\, \eta^\gamma =\eta \right\}$, where $\gamma=e^\uplambda$, so 
Lie$\U(1):=\left\{\uplambda : M \rarrow i \,\RR \simeq \mathfrak{u}(1) \, |\, \uplambda^\gamma =\uplambda \right\}$ (with $\mu,\nu,\ldots=0,1,2,3,4$). 
The field content, here in the absence of matter, for simplicity, is thus the EM gauge potential 1-form $\upphi=\lbrace{ A=A_{\mu} d x^{\,\mu} \rbrace}$. 
The~Maxwell Lagrangian reads
\begin{align} \label{MaxwellLagrangian}
    L_{\text{EM}}=- \frac{1}{4}F_{\mu \nu}F^{\mu \nu}\,,
\end{align}
with $F_{\mu \nu}:= \partial_{[\mu}A_{\nu]}$. The field equations are $\partial ^{\mu} F_{\mu \nu}=0$, and the Bianchi identities $\partial_{[\mu}F_{\nu \rho]}=0$ are fulfilled. Kinematically, we may say that $A_{\mu}$ is an object carrying 4 d.o.f. (it has 4 components). We also know that it transforms under the $\U(1)$ gauge symmetry as
\begin{align} \label{gauetrA}
    A^{\gamma} 
    =A+\gamma\-d\gamma
    =A + d \uplambda \,, \quad \text{that is}\quad A^{\gamma}_{\mu} = A_{\mu} + \partial_{\mu} \uplambda \,.
\end{align}
The Maxwell Lagrangian \eqref{MaxwellLagrangian}, being entirely written in terms of the gauge-invariant field strength $F_{\mu \nu}$, is \emph{strictly} invariant under \eqref{gauetrA}. Let us now consider a covariant functional constraint, the Lorenz gauge
\begin{align} 
    \partial^{\,\mu} A_{\mu}=0\,,
\end{align}
and perform a ``standard gauge fixing". 
We remind that a gauge fixing is a choice of local section \mbox{$\s: \U \subset \M \rarrow \Phi_{|\U}$} in field space $\Phi$. 
Concretely, it is specified by a gauge condition taking the form of an algebraic and/or differential equation on the field-theoretic variables, whose solutions constitute by definition the image of the local section $\s$. 
The gauge-fixing slice is the image of the local section $\s$. For consistency of the ``gauge-fixing constraint", we shall require the gauge-transformed field to still fulfill the same constraint,
\begin{align}
    \partial^{\,\mu} A_{\mu}^{\gamma} = 0 \quad \Rightarrow \quad \Box \uplambda = 0\,.
\end{align}
This defines the residual ``harmonic" gauge group $\U(1)^{\text{H}}:=\left\{\gamma=e^\uplambda \in \U(1)\, |\, \Box \uplambda=0 \right\} \subset \U(1)$, with gauge Lie algebra Lie$\U(1)^{\text{H}}$. 
On the other hand, we may now observe that the action only determines the dynamics of  three of the four components of $A_{\mu}$.
This is even clearer if we adopt a space-time splitting and analyze the component $A_{0}$: it is left undetermined. 
As a result, with the covariant gauge choice $\partial^{\,\mu} A_{\mu}=0$ one shall use the residual gauge freedom to entirely get rid of any redundancy, ending up with two physical propagating d.o.f., with helicity $\pm 1$.
\medskip

Now, to apply the DFM in the case of Maxwell EM (see \eg \cite{Berghofer-Francois2024}), we must show how a field-dependent dressing field may be constructed: the pattern we shall follow is quite typical. 
One starts by considering the ``Lorenz functional constraint"
\begin{align}
\label{dressedAmu}
    \partial^{\,\mu} A^{U}_{\mu} = 0\,, \quad \text{with } \quad 
    A^{U}_{\mu} := A_{\mu} + \partial_{\mu} u \,,
    \quad \text{ and } \quad 
    U=e^u: M \rarrow U(1)\,.
\end{align}
We solve it explicitly for $u$:
\begin{equation}
\partial^{\,\mu} A^{U}_{\mu} = \partial^{\,\mu} (A_{\mu} + \partial_{\mu} u)
=
0 \quad \Rightarrow \quad u=u[A] 
= - \Box^{-1}(\partial^{\,\mu} A_{\mu} )
+ g 
=:
u_{0}[A] + g \,, \quad \text{ with }\quad \Box g = 0 \,.
\end{equation}
We then check the gauge transformation of $U=U[A]:=e^{u[A]}$ 
to see if we are dealing with a field-dependent  element of $\U(1)$ or with a field-dependent dressing field. 
First, we find that $U_0=U_0[A]=e^{u_0[A]}$ is indeed of the latter kind since, by \eqref{gauetrA}, 
\begin{align}
    U_{0}^{\gamma} 
    := 
    U_0[A^\gamma]
    =
    e^{u_0[A^\gamma]}
    =
    e^{u_0[A]- \uplambda}
    =\gamma\- U_0 \,,
\end{align}
the defining property of a dressing field. 
Therefore   $U_{0} \notin \H$.
As far as $g$ is concerned, since it is field-independent, \ie not a functional of $A$, and just the generic mathematical solution of the homogeneous part of the equation defining $u$,  the natural gauge transformation for it would be $g^{\gamma}=g$ (``null hypothesis"). 
On the other hand, one may also think of it as an object transforming is some other way. But there is little basis to choose, from first principles, among all possibilities. 
Save for \emph{one} peculiar case: 
one may \emph{declare} that $g^{\gamma} = g+\uplambda$, which 
makes $\tilde U:= e^{-g}$ transform as 
$\tilde U^\gamma= e^{-g^\gamma}=e^{-g-\uplambda}=\gamma\-\tilde U$, 
meaning that $\tilde U=e^{-g}$ is a \emph{field-independent}, \ie \emph{ad hoc}, dressing field.
From this would follow that 
$U[A]=U_0[A] \tilde U\-$ is s.t. $U[A]^\gamma=U_0[A]^\gamma ({
\tilde U}^\gamma)\-=U[A]$, \ie $U[A] \in \U(1)$ is a \emph{field-dependent} gauge element. 
Two distinguished cases are then possible:

\smallskip
\begin{itemize}
\item $g^{\gamma} = g+\uplambda$, that is $U^{\gamma}=U$. 
This  is a constructive way of implementing a (\emph{field-dependent} and non-local) gauge fixing.  
Furthermore, since $\Box g=0$ by definition, the space of \emph{ad hoc} dressing fields $\tilde U$ is only preserved by $\U(1)^\text{H}$. 
So, we have
\begin{equation}
    \begin{aligned}
          A^{U}_{\mu} = A^{U_0}_{\mu} + \partial_{\mu} g \,,        \quad \text{ s.t. }\quad 
          \partial^{\,\mu} A^{U}_{\mu} \equiv 0 \equiv
          \partial^{\,\mu} (A^{U}_{\mu})^\gamma\,, 
          \quad \text{ for } \quad 
          \gamma \in \U(1)^\text{H}\,.
    \end{aligned}
\end{equation}
Here it is important to stress that the point of endowing by \emph{fiat} $g$  with this particular $\U(1)$-shift transformation (and to make $\tilde U=e^{-g}$ a dressing field), unnatural as it is, is just to ensure that $A^{U}_{\mu}$ is still a $\U(1)$-gauge potential.

\item $g^{\gamma}=g$ and $\Box g=0$, so
$U^{\gamma} = U_{0}^{\gamma}  ({\tilde U}^{\gamma})\- = \gamma\- U_0 {\tilde U}\-  =\gamma\- U$. Therefore, $U=U[A]$ is a \emph{field-dependent} dressing field, and we are now in the realm of the DFM, with $\tilde U =e^{-g} \in \G$ encoding transformations of the 2nd kind (\ie the ambiguity in the construction of the dressing field), which, we stress, are not part of the original gauge symmetry, $\U(1) \neq \G$.
We have then 
\begin{align}
    A^{U}_{\mu} = A^{U_0}_{\mu} + \partial_{\mu} g \,,       
    \quad \text{ s.t. } 
     \quad \partial^{\,\mu} A^{u}_{\mu} \equiv 0 \,,
     \quad \text{ and } \quad 
    (A^U_\mu)^\gamma = A^U_\mu\,, \quad \text{ for }\quad \gamma\in \U(1)\,.
\end{align}
The last condition, we stress, implies that $A^U$ is no more a $\U(1)$-gauge potential by definition. 
\end{itemize}

This second case is the one most interesting to us:
The dressed EM potential is  gauge-invariant and identically divergenceless by construction, providing a relational (self-dressed, non-local) variable in terms of which the physical content of the theory can be directly investigated. 
The ambiguity stemming from $g$ is clearly a mere artifact of the peculiar choice of functional constraint chosen to extract the dressing field and isolate the invariant degrees of freedom. 
It has no discernible physical significance, all the more so since
it is entirely independent of the  field $A$ whose d.o.f. and dynamics we are interested in.

\section{Massless Rarita-Schwinger model in a nutshell}
\label{RS model}

The massless RS model for the vector-spinor $\psi_{\mu}$ is defined, in flat spacetime, by the action \cite{Freedman:1976xh,Deser:1976eh,VanNieuwenhuizen:1981ae,Freedman:2012zz,RauschdeTraubenberg:2020kol,Weinberg:2000cr,Valenzuela:2022gbk,Valenzuela:2023aoa}
\begin{equation} \label{I}
    S_{RS}= \int d^{4} x\,L_{RS}=\int d^{4} x\;\left( -\frac{i}{2}\,
            \bar{\psi}_{\mu} \gamma^{\,\mu \nu \rho}\partial_{\nu} \psi_{\rho} \right)
            \,,
\end{equation}
where we are considering $\mu,\nu,\ldots=0,1,2,3$. 
We omit the spinorial index $\alpha$ of $\psi^\alpha_\mu$ and other spinors that will appear in the following for simplicity.
The field equations of the model are
\begin{equation} \label{RSeq}
    \gamma^{\,\mu \nu \rho}\partial_{\nu} \psi_{\rho} = 0\,,
\end{equation}
or, equivalently,
\begin{align}
    \slashed\partial \psi_{\mu} = \partial_{\mu} (\gamma^{\nu}\psi_{\nu}) \,, \quad \slashed\partial (\gamma^{\nu}\psi_{\nu}) = \partial^{\,\mu}\psi_{\mu} \,. \label{RSeq2h}
\end{align}
The theory is quasi-invariant under the Abelian gauge group of local $\sfrac{1}{2}$-spinorial translations 
\begin{align}
\label{Gauge-grp-T}
\T:=\left\{ \epsilon=\epsilon^\alpha: M \rarrow \mathbb{S}^{\sfrac{1}{2}}, x \mapsto \epsilon(x)\, |\, (\epsilon')^\epsilon =\epsilon'\right\}\,,
\end{align}
acting on the right on the space of RS fields by
\begin{equation} \label{gauge}
    \psi_{\mu} \to \psi^\epsilon_{\mu} = \psi_{\mu} + \partial_{\mu} \epsilon \,,
\end{equation}
so that  $(\psi^{\epsilon'})^\epsilon =(\psi+ d\epsilon')^\epsilon 
=
\psi^\epsilon+ d(\epsilon')^\epsilon 
=\psi+ d(\epsilon + \epsilon')
=\psi^{\epsilon +\epsilon'}
$.

We now introduce three decompositions of the RS field that are particularly suited to the investigation of its physical d.o.f., specifying the $\T$-gauge transformation of each of the resulting field components. 
This will provide the basis for applying the DFM to the different decompositions and comparing the corresponding dressed formulations, identifying the gauge-invariant propagating d.o.f. of the theory.

The first is the ``Clifford decomposition", which splits $\psi_\mu$ into its gamma-traceless and gamma-trace parts. 
The second is a ``refined decomposition" of $\psi_\mu$, introduced in \cite{Andrianopolietal}. 
Finally, we consider the Behrends-Fronsdal decomposition, which, despite involving non-local operators, proves particularly useful for isolating the physical d.o.f. of the theory and, upon dressing, elucidating their local dynamics.

\paragraph{Clifford decomposition}

One can decompose the vector-spinor $\psi_\mu$ as
\begin{align} 
\label{1/2+3/2}
\psi_{\mu} = \rho_{\mu} + \gamma_{\mu} \kappa \,,
\quad
\text{ with }
\quad
    \kappa := \frac{1}{4}\gamma^{\mu} \psi_{\mu} \,,
\ \text{ and }\ 
\gamma^\mu \rho_\mu \equiv 0 \,.
\end{align}
Note that
$\rho_{\mu} := \left(\delta_{\mu}^{\lambda}- \frac{1}{4}\gamma_{\mu} \gamma^{\lambda} \right)\psi_{\lambda}$.
The 16 components of $\psi_{\mu}$ are thus organized into 12 components of $\rho_{\mu}$ and 4 components of $\kappa$.
In terms of $\rho_{\mu}$ and $\kappa$, the Lagrangian in \eqref{I} reads
\begin{align} \label{L1/2-3/3}
    2i\,L_{RS}= \bar{\rho}^{\mu}\slashed{\partial}\rho_{\mu} - 6\, \bar{\kappa}\slashed{\partial}\kappa -2\bar{\rho}^{\nu}\partial_{\nu} \kappa+2\bar{\kappa}\partial^{\nu} \rho_{\nu} \,,
\end{align}
and the RS field equation \eqref{RSeq2h} splits as follows:
\begin{align} \label{RS3/2a}
    & \slashed{\partial}\rho_{\mu}- \gamma_{\mu} \slashed{\partial} \kappa -2\partial_{\mu} \kappa =0\,, \\ \label{RS3/2b}
    & 3\slashed{\partial}\kappa -\partial^{\,\mu}  \rho_\mu =0 \,.
\end{align}
Under the gauge transformation \eqref{gauge}, the fields $\rho_{\mu}$ and $\kappa$ transform as
\begin{align} 
\label{xi-xi'}
    \rho_{\mu} & \to \rho^\epsilon_{\mu} =\rho_{\mu} + \left(\delta_{\mu}^{\nu} -\frac{1}{4}\gamma_{\mu} \gamma^{\nu} \right)\partial_{\nu} \epsilon\,, \\
\label{zeta-zeta'}
    \kappa & \to \kappa^\epsilon= \kappa + \frac{1}{4}\slashed{\partial}\epsilon \,.
\end{align}
The ``conventional" approach in the literature is then to fix the gauge in order to identify the propagating d.o.f. of the theory. 
Two natural gauge choices are the Lorenz-like gauge condition, $\partial^{\,\mu}\psi_\mu=0$, and the gamma-tracelessness condition, $\gamma^{\,\mu}\psi_\mu=0$. In the former case, the RS field equations in the currently considered decomposition are 
\begin{align}
\label{RS3/2aingauge}    \slashed{\partial}\rho_{\mu}-2\partial_{\mu} \kappa=0\,,\quad \partial^{\,\mu}  \rho_\mu =0\,,\quad \slashed{\partial}\kappa=0\,.
\end{align}
With this gauge choice one then has to use the residual gauge freedom to identify the physical propagating content of the theory. 
On the other hand, the gamma-tracelessness condition leads to the following field equations:
\begin{align} \label{onlyrhoeom}
\slashed{\partial}\rho_{\mu} =0\,,\quad \partial^{\,\mu} \rho_\mu =0\,,\quad \kappa=0\,.  
\end{align}
This gauge choice requires no further fixing of the residual gauge freedom, as doing so would over-constrain the theory and unduly restrict its physical d.o.f.
Although the systems resulting from the two gauge choices may appear different, their equivalence can be established, in fact, by appropriately exploiting the residual gauge freedom in the Lorenz-like gauge.
The conventional treatment of the massless RS theory ultimately leads to the claim that only the spin-$3/2$ sector propagates, the spin-$1/2$ modes being entirely eliminated upon completion of the gauge-fixing procedure. 
This view is challenged in \cite{Andrianopolietal}, which revisits both the Lorenz-like gauge (with the residual gauge freedom appropriately exploited) 
and the gamma-traceless gauge. 
What we aim to establish further in the present work is the existence of a gauge-invariant, propagating spin-$1/2$ field by means of the DFM, without resorting to any gauge choice.

\paragraph{Refined vector-spinor decomposition}

Notice that in the Clifford decomposition \eqref{1/2+3/2} neither $\rho_\mu$, nor $\kappa$ are gauge-invariant. 
On the other hand, one may consider decompositions which already exhibit explicitly gauge-invariant components.
One such case is given by the following ``refined" vector-spinor decomposition:
\begin{equation}\label{emans}
\psi_\mu=\xi_\mu+\gamma_\mu b+\partial_\mu a\,,
\quad \text{ with } \ \
\gamma^{\,\mu}\xi_\mu\equiv0
\ \ \text{ and }\ \
\partial^{\,\mu}\xi_\mu\equiv0 \,,
\end{equation}
and where $b$ and $a$ are defined by the coupled system of equations
\begin{equation}
\begin{aligned}
\label{system}
& \gamma^{\,\mu} \psi_\mu = 4 b + \slashed{\partial} a \,, \\
& \partial^{\,\mu} \psi_\mu = \slashed{\partial} b + \Box a \,,
\end{aligned}    
\end{equation}
with $\Box=\partial^{\,\mu} \partial_{\mu} = \slashed{\partial}\slashed{\partial}$.
The 16 off-shell components of $\psi_\mu$ are distributed as 8 components in $\xi_\mu$, 4 in $b$, and 4 in $a$. 
We observe that the fields $\xi_\mu$ and $b$ are gauge-invariant, while the spinor field $a$ transforms under \eqref{gauge} as
\begin{align}
\label{gaugetraa}
    a\to a^\epsilon = a+\epsilon\,.
\end{align}
The  (off-shell) correspondence between the fields of the Clifford decomposition \eqref{1/2+3/2} and those of \eqref{emans} is:
\begin{equation}
\label{emmap} \kappa=b+\frac14\slashed{\partial}a\,,
 \quad
 \rho_\mu=\xi_\mu-\frac 14 \gamma_\mu\slashed{\partial}a+\partial_\mu a\,, 
 \quad
 \partial^{\,\mu}\rho_\mu=\frac34\Box a\,.
\end{equation}
One may then express the RS Lagrangian \eqref{I}  in terms of $\xi_{\mu}$, $b$, and $a$: both $\xi_\mu$ and $b$ have Dirac-like kinetic terms, while $a$ is absent from the bulk Lagrangian, only appearing as a boundary contribution.  
Inserting \eqref{emmap} into \eqref{RS3/2a} and \eqref{RS3/2b}, the RS field equations then become
\begin{equation}\label{emeom}
 \slashed{\partial}b=0\,,
 \quad \slashed{\partial}\xi_\mu=2\partial_\mu b\,,
\end{equation} 
with no equation for $a$. 
We thus have a system in which the spin-$1/2$ sector acts as a source of the spin-$3/2$ \mbox{sector in $\xi_\mu$}.

One may then discuss the typical gauge choices in the current decomposition, which \eqref{system} makes especially transparent. 
Imposing gamma-tracelessness (\ie fixing $\kappa=0$ in \eqref{emmap}) implies that $a$ is  a function of $b$,
$\spartial a=-4 b$, \ie $a=-4\spartial^{-1}b$.
Kinematically, this selects the subgroup $\T^{\text{\tiny{D}}}=\left\{\, \epsilon \in \T\, |\, \slashed{\partial} \epsilon =0\, \right\} \subset \T$ as residual gauge symmetry.
On-shell, since $\slashed{\partial}b=0$, one has $\Box a=0$, so the subgroup 
$\T^{\text{\tiny{KG}}}=\left\{\, \epsilon \in \T\, |\, \Box \epsilon =0\, \right\} \subset \T$ is dynamically selected (note that $\T^{\text{\tiny{D}}} \subseteq \T^{\text{\tiny{KG}}}$). 
Remark also that, by \eqref{system} again, $\partial^{\,\mu}\psi_\mu=0$ arises as a dynamical constraint.
In the Lorenz-like gauge, one would get $\Box a = -\slashed{\partial} b$, \ie $a=-\slashed{\partial}^{-1}b$, and the subgroup $\T^{\text{\tiny{KG}}} \subset \T$ is kinematically selected.
On-shell, we again get $\Box a=0$, but one does not get $\gamma^{\,\mu}\psi_\mu=0$ as a constraint.
We remark that, either way, 
$b$ is not required to vanish and remains a propagating field.

\paragraph{Behrends-Fronsdal decomposition}

Another useful decomposition is the Behrends-Fronsdal decomposition
\cite{Behrends:1957rup,VanNieuwenhuizen:1981ae,Ogievetsky:1976qs,Valenzuela:2023aoa}.
Following \cite{VanNieuwenhuizen:1981ae}, the projectors used to implement it are built in terms of the following operators:
\begin{align} \label{operatorshatgw}
    \hat \gamma_{\mu} := \gamma_{\mu} - w_{\mu} \,, \quad w_{\mu} := \slashed{\partial}^{-1}\partial_{\mu} \,,
\end{align}
s.t.
\begin{align} \label{propopD4}
    \hat \gamma_{\mu} \hat \gamma^{\,\mu} = 3 \,, \quad w_{\mu} w^{\,\mu} = 1 \,, \quad \hat \gamma_{\mu} w^{\,\mu} = 0 \,, \quad \gamma^{\,\mu} w_{\mu} = 1 \,, \quad \lbrace{\hat{\gamma}^{\,\mu},\slashed{\partial} \rbrace}=0 \,.
\end{align} 
Then, given $\theta_{\mu}{}^{\nu}:= \delta_{\mu}{}^{\nu}-w_{\mu} w^{\nu}$, 
one defines 
\begin{equation}
P^{TT}{}_{\mu}{}^ \nu
=
\theta_{\mu}{}^\nu -
\frac{1}{D-1} \hat\g_\mu \hat\g^\nu\,,\quad \mathbb{P}^N{}_{\mu}{}^\nu=
\frac{1}{D-1} \hat\g_\mu \hat\g^\nu \,, \quad \mathbb{P}^L{}_{\mu }{}^\nu= w_\mu
w^\nu\,,
\end{equation} 
These operators decompose the identity operator on vector-spinors; the latter are then split 
in the three sectors
\begin{equation}
\begin{aligned}
\label{spblproj}
 \psi_{\mu} 
 :=&\,
(\mathbb{P}^{TT }\psi)_{\mu}
+
(\mathbb{P}^{N}\psi)_{\mu}
+
(\mathbb{P}^{L}\psi)_{\mu}  \\
 =&\,
 \xi_{\mu} + \hat{\gamma}_{\mu} \zeta + w_{\mu} \lambda \,, 
 \quad \quad
 \text{ with }
 \quad
    \xi_\mu:={{\mathbb{P}^{TT}}_\mu} ^\nu\vspin_\nu \,, \quad \lambda:=
        w^{\,\mu} \psi_\mu = \frac{\partial^{\,\mu}}{\slashed\partial} \psi_\mu\,,\quad
        \zeta:=\frac{1}{3} \hat\g^{\,\mu} \psi_\mu\,,
\end{aligned}
\end{equation}
where $\xi_\mu$ is s.t. $\hat\gamma^{\,\mu} \xi_{\mu}\equiv 0$ and $w^{\,\mu} \xi_\mu \equiv 0$.
It turns out that $\xi_{\mu}$ and $\zeta$ are gauge-invariant, so the only component supporting the gauge transformation is the spin-$1/2$ spinor $\lambda$:
by \eqref{gauge}, 
\begin{align}
    \lambda \to \lambda^{\epsilon} = \lambda + \slashed \partial \epsilon \,.
\end{align}
The correspondence between the refined decomposition \eqref{emans} and the Behrends-Fronsdal decomposition \eqref{spblproj} is:\footnote{In the last equality of \eqref{bfmap}, the inverse Dirac operator is understood modulo homogeneous solutions.
}
\begin{align}\label{bfmap}
\xi_\mu^{\text{\,\tiny{(ref)}}}
=
\xi_\mu^{\text{\,\tiny{(BF)}}}\,,
\quad
3\zeta+\lambda=4 b+\spartial a\,,\quad
 \lambda=b+\spartial a\,, \quad \zeta=b\,,\quad
 a=\spartial^{-1}(\lambda-\zeta)\,.
 \end{align}

\smallskip
In the following, we analyze the RS model through the lens of the DFM, considering the various decompositions introduced above and directly identifying the gauge-invariant propagating d.o.f., relationally co-defined through self-dressing.

\section{Dressing Field Method for the Rarita-Schwinger model}
\label{Dressing Field Method for the Rarita-Schwinger model}

We shall now dress the field variable $\psi_{\mu}$ of the RS model via the DFM, thereby obtaining  a relational, gauge-invariant variable, as first done in \cite{JTF-Ravera2024-SUSY} (see also \cite{JTF-Ravera2025DFMSusyReview&Misu}, where the dressed BRST formulation is given,  and \cite{JTF-Ravera2025offshellsusy}). 
Here~we refine the analysis by also considering transformations of the 2nd kind.

\paragraph{DFM for the gamma-tracelessness functional constraint}

Let us start by revisiting the gamma-tracelessness condition on $\psi_{\mu}$ from the perspective of the DFM. 
Considering
$u=u^{\alpha}$ with values in the additive \emph{group} of spinorial translations,
we define the dressed field
\begin{align}
    \psi^{u}_{\mu} := \psi_{\mu} + \partial_{\mu} u \,,
\end{align}
 and solve for $u$ the ``functional gamma-trace constraint" on $\psi^{u}_{\mu}$:
\begin{align}
\label{gammatrfn}
    \gamma^{\,\mu} \psi^{u}_{\mu} = 0 \quad \Rightarrow \quad u[\psi] = - \slashed
    {\partial}^{-1}(\gamma^{\,\mu} \psi_{\mu}) + g =: u_{0} + g \,, \quad \text{ s.t. }
    \quad \slashed{\partial}g = 0 \,.
\end{align}
By the decomposition and definition in \eqref{1/2+3/2}, we have
that $u_0=u_0[\psi]= - 4\slashed{\partial}^{-1}\kappa$: 
It is a field-dependent Abelian dressing field, transforming indeed, given \eqref{zeta-zeta'}, as
\begin{align}
 u_0[\psi]^\epsilon 
 =
 u_0[\psi^\epsilon]
 =
 u_0[\psi]- \epsilon \,.
\end{align} 
As in the EM case in Section \ref{Maxwell model as a simple example}, we may declare that $g^{\epsilon} = g + \epsilon$, making it  an ``inverse" field-independent Abelian dressing, and leading to  $u=u[\psi]$ being a field-dependent gauge parameter, and $\psi^u$ being a field-dependent gauge-fixing of $\psi$ satisfying the gamma-tracelessness condition, which is preserved (like the space of $g$ fields) by the subgroup  $\T^{\text{mD}}=\left\{ \epsilon \in \T\, |\, \slashed{\partial} \epsilon =0 \right\}$ of `massless Dirac' parameters.

On the other hand, under the null hypothesis, the group $\G =\big\{\, g:M \rarrow \mathbb{S}^{\sfrac{1}{2}}\, |\, g^{\epsilon} = g\, \text{ and }\,\slashed{\partial}g = 0 \,\big\}$ encodes the transformations of the 2nd kind of the DFM, \ie ``ambiguity" in the dressing. 
It can be considered to act on the space of dressed fields $\psi^{u_0}$ by $(\psi^{u_0})^g=\psi^{u_0}+ dg$, 
and it thus leaves quasi-invariant 
the dressed Lagrangian and dressed field equations ($\G$ is a symmetry of the dressed formulation). 
Notice that $\G \neq \T$.
We have that $u$ is a dressing field, with proper transformation captured by $u_{0}$, and $\gamma^{\,\mu} \psi^{u}_{\mu} \equiv 0$ for the dressed field-variable $\psi^{u}_{\mu}$. Moreover, we observe that $\psi^{u}_{\mu} \equiv \rho^{u}_{\mu}$. Indeed, applying the DFM rule of thumb to the gamma-trace decomposition, we get
\begin{align}
    & \kappa^{u} = \kappa + \frac{1}{4}\slashed{\partial}u = \kappa - \kappa \equiv 0 \,,              \\
    & \rho^{u}_{\mu} = \rho_{\mu} - \frac{1}{4}\gamma_{\mu} \slashed{\partial}u + \partial_{\mu} u \,.
\end{align}
Note that $g$ appears (only) in $\rho^{u}_{\mu}$, which is gauge-invariant by construction, in the $\partial_{\mu} u$ term. We have
\begin{align} \label{rhog}
    \rho_{\mu}^{u}= \rho_{\mu} - \frac{1}{4}\gamma_{\mu} \slashed{\partial}u_{0} + \partial_{\mu} u_{0} + \partial_{\mu} g = \rho^{u_0}_\mu + \partial_{\mu} g \,.
\end{align}
The RS field $\psi^{u}_{\mu}$ is now interpreted as a relational, self-dressed field-variable.
Moving on to the dynamics, the dressed RS field equations are
\begin{align}
    \gamma^{\,\mu \nu \rho}\partial_{\nu} \psi^{u}_{\rho} = 0 \quad \Rightarrow \quad \partial^{\,\mu} \psi_{\mu}^{u} = 0 \,, \quad \slashed{\partial}\psi^{u}_{\mu} = 0 \,.
\end{align}
Since $\kappa^u\equiv 0$, the on-shell constraint $\partial^{\,\mu} \psi_{\mu}^{u} = 0$ is actually $\partial ^{\,\mu} \rho_{\mu}^{u} = 0$, and $\slashed{\partial}\psi^{u}_{\mu} = 0$ is the Dirac equation for the dressed physical field $\rho_{\mu}^{u}$, $\slashed{\partial}\rho_{\mu}^{u} = 0$. 
The \emph{gauge-invariant} d.o.f. obeying the above field equations are thus carried entirely by $\rho_{\mu}^{u}=\rho^{u_0}_\mu + \partial_{\mu} g$. In particular, $\rho_{\mu}^{u}$ (or, equivalently, $\rho^{u_0}_\mu$) still contains both a physical spin-3/2 and a physical spin-1/2 contributions. The analysis below will further clarify this.\footnote{Let us note that one can also perform an analogous procedure to eliminate the gamma-traceless component of $\psi_{\mu}$, namely by imposing the condition $\rho^{u}_\mu=0$. The only component that survives in this case is $\kappa^{u}$. This application of the DFM reduces the gauge symmetry in a non-local manner, through the introduction of the inverse of a field-dependent operator, see \cite{JTF-Ravera2024ususyDFM,JTF-Ravera2025DFMSusyReview&Misu}. It reproduces the so-called ``matter ansatz" of \emph{unconventional supersymmetry} \cite{Alvarez:2011gd}, as it leads to the Matter-Interaction Supergeometric Framework \cite{JTF-Ravera2024ususyDFM,JTF-Ravera2025DFMSusyReview&Misu}.}

\paragraph{DFM for the divergenceless functional constraint}

Alternatively, one can  solve 
the (Lorenz-like) ``divergenceless functional constraint" on $\psi^{u}_{\mu}:= \psi_{\mu} + \partial_{\mu} u$:
\begin{align}
    \partial^{\,\mu} \psi^{u}_{\mu} = 0 \quad \Rightarrow \quad u[\psi] = - \Box^{-1}(\partial^{\,\mu} \psi_{\mu}) + g =: u_{0} + g \,, \quad \text{ s.t. }
    \quad \Box g = 0 \,.
\end{align}
Again, the object $u_{0}$ transforms as a dressing field: $u^{\epsilon}_{0} = u_{0} - \epsilon$. It is thus a field-dependent dressing field. 
As far as $g$ is concerned, the narrative is the same as above.
Considering $g^{\epsilon} = g$, \ie $g\in \G$, with $\Box g = 0$, we have that this encodes the transformations of the 2nd kind of the DFM. 
Hence, $u$ is a dressing field, with proper transformation captured by $u_{0}$, and $\partial^{\mu} \psi^{u}_{\mu} \equiv 0$ for the dressed field $\psi^{u}_{\mu}$. 

\smallskip
Up to now, we have employed the DFM to construct manifestly gauge-invariant variables, namely the dressed counterpart $\psi^u_\mu$ of the bare vector-spinor $\psi_\mu$. 
This construction, however, does not yet explicitly disentangle the gauge-invariant spin-$3/2$ and spin-$1/2$ sectors. 
We therefore turn to the DFM analysis of the Behrends-Fronsdal decomposition, in which these gauge-invariant components are explicitly identified.
In doing so, we also highlight the connection with the refined vector-spinor decomposition and, by extension, with the Clifford decomposition, making use of the relations previously established between these different decompositions.

\subsection{DFM for the Behrends-Fronsdal and related decompositions}
\label{DFM with the operators from the Behrends--Fronsdal spin-block
projectors}

We consider the Behrends-Fronsdal decomposition \eqref{spblproj} and apply the DFM, showing explicitly the manifestly relational, invariant (self-dressed) and propagating d.o.f. of the RS model. 
We also compare the results obtained by applying the DFM to this decomposition with those arising from the other decompositions introduced in Section \ref{RS model}. 
The agreement between these different parametrizations of the RS field further corroborates our findings, and highlights their independence from the particular decomposition adopted.
 
From  \eqref{spblproj} follows that
\begin{align}
     \partial^{\,\mu} \psi_{\mu} = \slashed{\partial}\lambda \,, 
    \quad
     \gamma^{\,\mu} \psi_{\mu} = 3 \zeta + \lambda \,.
\end{align}
Also, note that the correspondence between the fields in the Behrends-Fronsdal decomposition \eqref{spblproj} and those of the Clifford decomposition \eqref{1/2+3/2} is
\begin{align}
    \kappa=\frac{1}{4}(3\zeta+\lambda) \,, \quad \rho_\mu = \xi_\mu + \left(\frac{1}{4}\gamma_\mu - w_\mu \right)(\zeta - \lambda)\,.
\end{align}
These, together with \eqref{emmap} and \eqref{bfmap}, allows to fully map the Clifford, refined vector-spinor, and Behrends-Fronsdal decompositions into one another.
Moreover, in the Behrends-Fronsdal decomposition the RS field equations read
\begin{align}
    \slashed{\partial}\xi_{\mu} = 2 \partial_\mu \zeta \,, 
    \quad \slashed{\partial}\zeta = 0 \,.
\end{align}
Using the DFM rule of thumb, we shall now define the dressed field $\psi_{\mu}^{u} := \psi_{\mu} + \partial_{\mu} u$ and solve for $u$ the functional constraints on $\psi^{u}_{\mu}$.

\paragraph{Gamma-traceless dressing in the Behrends-Fronsdal decomposition}

Starting from $\gamma^{\mu} \psi^{u}_{\mu} =0$ and solving it explicitly for $u$,  one finds $u[\psi] = - \slashed{\partial}^{-1}(\gamma^{\,\mu} \psi_{\mu}) + g =: u_{0} + g$, s.t. $\slashed{\partial}g = 0$ 
and $g^{\epsilon}=g$. Hence, we get the following dressed fields:
\begin{align} 
\label{drxizetla}
\xi_{\mu}^{u} = \xi_{\mu} \,, \quad
\zeta^{u} = \zeta \,, \quad
\lambda^{u} = - 3 \zeta \,,
\end{align}
meaning that the invariant d.o.f. we are left with are those of $\xi_{\mu}^{u} =\xi_{\mu}$ and $\zeta^{u}=\zeta$ only, the gauge-invariant field variable $\lambda^{u}$ being now proportional to $\zeta$. The dressed RS field equations therefore coincide with the ``bare" ones: $\slashed{\partial}\xi_{\mu}^{u} = 2 \partial_\mu \zeta^u$, $\slashed{\partial}\zeta^{u}= 0$, with $\xi_\mu^u \equiv \xi_\mu$ and $\zeta^u \equiv \zeta$.
The dressed field $\lambda^u$ is given in terms of the gauge-invariant $\zeta$ itself, so the physical, gauge-invariant propagating fields are just $\xi_\mu^u \equiv \xi_\mu$ and and $\zeta^u \equiv \zeta$.
Of course, the field equations also trivially imply $\Box \lambda^u=0$.

We observe that all of this is also in perfect agreement with the other dressing previously discussed in the gamma-trace decomposition and yielding $\kappa^u\equiv0$, which, in the case at hand, is precisely $\lambda^u=-3 \zeta$.
Most importantly, as far as $\rho^u_\mu$ is concerned, one now gets the relation $\rho^u_\mu=\xi^u_\mu + 4(\frac{1}{4}\gamma_\mu - w_\mu) \zeta^u$, which in fact shows explicitly that the dressed field $\rho^u_\mu$ of the gamma-trace decomposition still contains both a spin-3/2 and a spin-1/2 fields, both gauge-invariant and physical.
Indeed, the dressed field equation for $\rho^u_\mu$ precisely boil down, when expressed in terms of $\xi^u_\mu$ and $\zeta^u$, to $\spartial \zeta^u=0$ and $\slashed{\partial}\xi_{\mu}^{u} = 2 \partial_\mu \zeta^u$. 

We may also compare this result with what is obtained in the dressed theory when the refined vector-spinor decomposition \eqref{emans} is considered, using the relations \eqref{bfmap}.
The dressing field constructed in this case reads $u = - 4 \spartial^{-1} b - a + g$, s.t. $\spartial g=0$, and the dressed fields are thus $\xi_\mu^u=\xi_\mu$, $b^u=b$, $a^u=-4 \spartial^{-1}b+g$.
One can then easily show that the dressed RS field equations read
$\slashed{\partial}\xi_{\mu}^{u} = 2 \partial_\mu b^u$, $\slashed{\partial}b^{u}= 0$. 
We also have, consistently, $\Box a^u = \Box g =0$, as $\spartial g=0$ by definition.
Note that the dressed field $a^u$ is gauge-invariant but expressed in terms of the (non-physical) $g$ and of the gauge-invariant field $b=b^u$, whose physical and dynamical contribution is already kept into account in $\spartial b^u \equiv \spartial b=0$.

\paragraph{Divergenceless dressing in the Behrends-Fronsdal decomposition}

On the other hand, considering $\partial^{\mu} \psi^{u}_{\mu}=0$
and solving it for $u$, we get $u[\psi] = - \Box^{-1}(\partial^{\,\mu}
\psi_{\mu}) + g =: u_{0} + g$, s.t., now, $\Box g = 0$, with
$g^{\epsilon}=g$ (note that, still, $\slashed{\partial}g \neq 0$). The dressed fields now read
\begin{align} 
\label{drxizetla2}
\xi_{\mu}^{u} = \xi_{\mu} \,, \quad
\zeta^{u} = \zeta \,, \quad \lambda^{u} = \slashed{\partial}g \,,
\end{align}
where we notice that $g$ does not disappear from the dressed, gauge-invariant fields, as $\lambda^{u}$ is given in terms of it. We may now observe that the dressed RS field equations are the same as above; for consistency of the construction (since $\Box g =0$), we also obtain $\slashed{\partial}\lambda^{u} \equiv \Box g = 0$.

Again, one can compare with the case of the refined vector-spinor decomposition \eqref{emans}, using \eqref{bfmap}. 
We get the dressing field $u=- \spartial^{-1}b - a + g$, and thus the dressed fields $\xi_\mu^u=\xi_\mu$, $b^u=b$, $a^u=- \spartial^{-1}b+g$. 
The dressed field equations for the physical fields are
$\slashed{\partial}\xi_{\mu}^{u} = 2 \partial_\mu b^u$, $\slashed{\partial}b^{u}= 0$. 
We also have, consistently, $\Box a^u =0$.

\smallskip
All the decompositions adopted and the dressing operations performed yield the same result: the dressed RS field equations propagate both a spin-3/2 and a spin-1/2 fields.
In the gamma-trace decomposition, it is just more difficult to explicitly identify these gauge-invariant components, whereas in the refined vector-spinor decomposition and the Behrends-Fronsdal decomposition, it is more straightforward to identify them.

\section{Conclusions}
\label{Conclusions}

In this work, we have revisited the physical content of the free, massless RS theory in four spacetime dimensions from the perspective of the DFM. 
Our main result is that the reduction of the fermionic gauge symmetry through the construction of manifestly gauge-invariant relational variables does not entail the disappearance of the spin-$1/2$ sector. 
Rather, the dressed formulation exhibits both a spin-$3/2$ and a spin-$1/2$ propagating field, thereby providing further support for physical content of the massless RS model beyond the conventional helicity-$\pm 3/2$ picture.

A distinctive aspect of our analysis is that the identification of the physical d.o.f. proceeds without resorting to any gauge-fixing prescription. 
The distinction between gauge redundancy and physical field content is made explicit at the kinematical level through the construction of field-dependent dressings. 
In particular, we have shown how functional constraints formally analogous to conventional gauge conditions can be used to construct dressed variables rather than to select representatives within gauge orbits. 
This also allowed us to clarify the different roles played by residual gauge transformations in a gauge-fixed formulation and by transformations of the 2nd kind in a dressed formulation. 
The latter should not be mistaken for a remnant of the original gauge symmetry.
As a preliminary illustration of these aspects, we reconsidered Maxwell's EM within the DFM framework.
In the RS case, we have explored different dressing constructions based on the gamma-tracelessness and divergencelessness functional constraints, comparing their implementation in the Clifford, refined vector-spinor, and Behrends-Fronsdal decompositions. 
The latter are particularly instructive, making the spinorial content of the dressed vector-spinor explicit. 
The resulting gauge-invariant spin-$1/2$ field $\zeta^u$ obeys the massless Dirac equation, while its derivatives source the field equation for the gauge-invariant vector-spinor $\xi_\mu^u$. 
The DFM analysis developed here shows how the spin-$1/2$ contribution can be made manifest within the relational field content of the theory, independently of the subtleties associated with gauge fixing and the treatment of residual gauge freedom (thus complementing \cite{Andrianopolietal}).

A particularly compelling development would be to extend the present analysis to supergravity, where the gravitino is no longer an isolated free field but belongs to an interacting supermultiplet. 
It would be interesting to investigate how the relational field content identified here is affected by the coupling to the gravitational sector and by the richer symmetry structure of the full theory -- since, in particular, in minimal supergravity the spin-$1/2$ contribution enters the \emph{nonlinear} supersymmetry transformations (see also \cite{JTF-Ravera2024-SUSY}). 
For instance, assuming a covariant extension of the parametrization 
adopted here, the gamma-trace functional constraint in \eqref{gammatrfn} would yield, in four dimensions 
and modulo homogeneous solutions,
$\psi_\mu^u =
\xi_\mu^u+
\left(\gamma_\mu^u-
4D_\mu^u(\slashed D^u)^{-1}\right)\zeta^u$,
where $D_\mu^u$ denotes the Lorentz-covariant derivative 
constructed from the dressed spin connection.
Since both the vielbein and the spin connection transform under 
local supersymmetry, the dressing is expected to induce nontrivial corrections to both $\xi_\mu$ and $\zeta$, whose precise form and dynamical implications we intend to explore in forthcoming work.
A natural geometrical setting for such an investigation would be superspace, where the bosonic and fermionic sectors can be treated within a unified supergeometrical framework. 
This would also motivate a systematic formal and fully-fledged development of a supergeometrical version of the DFM (super-DFM), along the lines anticipated in \cite{JTF-Ravera2024-SUSY,JTF-Ravera2025DFMSusyReview&Misu}, providing the appropriate mathematical tools for the construction and dynamical characterization of relational superfields.

More broadly, the present investigation illustrates how the DFM can serve not only as a tool for achieving manifest gauge invariance, but also as a means of reassessing the physical content of gauge field theories. 
The relational perspective it affords may prove particularly valuable in theories with intricate symmetry structures, \eg gauged supergravity models, where the distinction between gauge redundancy and physical dynamics is not immediately transparent.

\section*{Acknowledgments}

We thank  M. Valenzuela,  J. Zanelli, and L. Andrianopoli for discussions on the issue of the physical degrees of freedom in the massless Rarita-Schwinger model.
J.F. is supported by the Austrian Science Fund (FWF), grant \mbox{[P 36542]}, and by the Czech Science Foundation (GAČR), grant GA24-10887S. L.R. is supported by the project GrIFOS, YOUR MSCA SoE, CUP E13C24003600006. This study was supported by the European Union - NextGenerationEU, under the Italian National Recovery and Resilience Plan (PNRR), Mission 4 Component 2 Investment 1.2, funding scheme ``Young Researchers" (D.D. 201 del 3.7.2024). 
This work was entirely the product of human minds. 
AI tools were used to assist with language editing (typographical and grammatical corrections). 

\bibliography{physicaldofdr.bib}

\end{document}